\documentclass[aps,prl,onecolumn,10pt,superscriptaddress,longbibliography,frontmatterverbose]{revtex4-2}

\usepackage{graphicx}
\usepackage{color}
\usepackage{amsfonts}

\usepackage{isomath}
\usepackage{amsmath}
\usepackage{amsthm}
\usepackage{amsfonts}
\usepackage{amssymb}
\usepackage{fdsymbol}
\usepackage{braket}
\usepackage{gensymb}

\let\oldAA\AA
\renewcommand{\AA}{\text{\normalfont\oldAA}}

\begin{document}

\title{Imaging uphill intervalley exciton scattering in monolayer MoSe$_2$}

\author{Thomas S. Nielsen}
\affiliation{Department of Physics and Astronomy, Aarhus University, 8000 Aarhus C, Denmark}

\author{Suman Kumar Chakraborty}
\affiliation{Materials Science Centre, Indian Institute of Technology, Kharagpur 721302, India}

\author{Zhihao Jiang}
\affiliation{Department of Physics and Astronomy, Aarhus University, 8000 Aarhus C, Denmark}

\author{Anders S. Mortensen}
\affiliation{Department of Physics and Astronomy, Aarhus University, 8000 Aarhus C, Denmark}

\author{Gesa-R. Siemann}
\affiliation{Department of Physics and Astronomy, Aarhus University, 8000 Aarhus C, Denmark}

\author{Jennifer Ridgen}
\affiliation{Central Laser Facility, STFC Rutherford Appleton Laboratory, OX11 0QX, Harwell, UK}

\author{Bruce Weaver}
\affiliation{Central Laser Facility, STFC Rutherford Appleton Laboratory, OX11 0QX, Harwell, UK}

\author{Yu Zhang}
\affiliation{Central Laser Facility, STFC Rutherford Appleton Laboratory, OX11 0QX, Harwell, UK}

\author{Emma Springate}
\affiliation{Central Laser Facility, STFC Rutherford Appleton Laboratory, OX11 0QX, Harwell, UK}

\author{Charlotte E. Sanders}
\affiliation{Central Laser Facility, STFC Rutherford Appleton Laboratory, OX11 0QX, Harwell, UK}
\affiliation{SUPA, School of Physics and Astronomy, University of St Andrews, North Haugh, St Andrews, KY16 9SS, UK}

\author{Kenji~Watanabe}
\affiliation{Research Center for Electronic and Optical Materials, National Institute for Materials Science, 1-1 Namiki, Tsukuba 305-0044, Japan.}

\author{Takashi~Taniguchi}
\affiliation{Research Center for Materials Nanoarchitectonics, National Institute for Materials Science,  1-1 Namiki, Tsukuba 305-0044, Japan.}

\author{Yong P. Chen}
\affiliation{Department of Physics and Astronomy, Aarhus University, 8000 Aarhus C, Denmark}

\author{Tony F. Heinz}
\affiliation{Stanford Institute for Materials and Energy Sciences, SLAC National Accelerator Laboratory, Menlo Park, California 94025, United States}
\affiliation{Department of Applied Physics, Stanford University, Stanford, CA 94305, United States}

\author{Søren Ulstrup}
\affiliation{Department of Physics and Astronomy, Aarhus University, 8000 Aarhus C, Denmark}

\author{Philip Hofmann}
\affiliation{Department of Physics and Astronomy, Aarhus University, 8000 Aarhus C, Denmark}

\author{Prasana K. Sahoo}
\affiliation{Materials Science Centre, Indian Institute of Technology, Kharagpur 721302, India}

\author{Chakradhar Sahoo}
\altaffiliation{Corresponding author: sahoo1@phys.au.dk}

\altaffiliation{Present address: RPTU-Kaiserslautern-Landau, 67663-Kaiserslautern, Germany.}
\affiliation{Department of Physics and Astronomy,
Aarhus University, 8000 Aarhus C, Denmark}

\begin{abstract}
Intervalley exciton scattering governs nonequilibrium exciton dynamics in 2D semiconductors, yet previous studies have focused primarily on energetically downhill or resonant transfer to momentum-indirect states. Here, we use microfocused time- and angle-resolved photoemission spectroscopy to image ultrafast K-to-Q exciton scattering in monolayer MoSe$_2$ and reveal its strong suppression upon cooling. The Q-valley exciton photoemission signal lies $50\pm20$~meV above its K-related counterpart, providing experimental evidence for energetically uphill exciton scattering. At low temperatures, the K-valley relaxation becomes increasingly dependent on excitation fluence, consistent with nonlinear exciton recombination increasing with the lack of intervalley scattering. Our results reveal the interplay between energetically uphill exciton intervalley scattering and nonlinear recombination, establishing a distinct regime of ultrafast exciton dynamics compared with tungsten-based 2D semiconductors.
\end{abstract}

\maketitle
Strongly bound excitons in two-dimensional (2D) transition-metal dichalcogenides (TMDCs) arise from strong Coulomb interactions enabled by reduced dielectric screening and quantum confinement~\cite{mak2010atomically, chernikov2014exciton, ugedaGiantBandgapRenormalization2014}. Beyond optically bright exciton states, momentum-indirect dark exciton states, involving carriers residing in inequivalent valleys of the Brillouin zone (BZ), play a central role in determining exciton lifetimes and relaxation pathways~\cite{zhangMagneticBrighteningControl2017, robertMeasurementSpinforbiddenDark2020, moody2016exciton}. The formation of momentum-indirect excitons involves intervalley scattering between excitonic states with different center-of-mass momenta and competes with nonlinear recombination processes~\cite{selig2016excitonic,seligDarkBrightExciton2018}. These processes are challenging to distinguish using conventional optical spectroscopies, motivating momentum-resolved measurements of nonequilibrium exciton dynamics~\cite{reutzelProbingExcitonsTimeresolved2024}.

Time- and angle-resolved photoemission spectroscopy (TR-ARPES) and momentum microscopy techniques have enabled direct tracking of ultrafast intervalley exciton dynamics in tungsten-based TMDCs, resolving population transfer from KK excitons, where the hole and electron components both reside at the K-valley located at the BZ corners, to momentum-indirect KQ excitons, where the electron component is scattered to the Q-valley along the $\mathrm{\Gamma}$-K direction. These studies have found the KQ exciton state to be energetically below the KK state by a few hundred meV for bulk WSe$_2$~\cite{bertoni2016generation, dongDirectMeasurementKey2021}, by up to 70 meV for monolayer (ML) WSe$_2$~\cite{madeo2020directly, manExperimentalMeasurementIntrinsic2021,bangeUltrafastDynamicsBright2023,schmittFormationMoireInterlayer2022}, and nearly resonant with the KK state for ML WS$_2$~\cite{kunin2023momentum, wallauerMomentumResolvedObservationExciton2021, zhuHolisticViewDynamics2025}. This exciton energy landscape allows for rapid population transfer to the momentum-indirect KQ exciton state through phonon-assisted intervalley scattering.

In contrast to tungsten-based TMDCs, theoretical studies suggest that the momentum-indirect KQ exciton state in molybdenum-based TMDCs may lie above the optically bright KK exciton by 30 to 130~meV in ML MoSe$_2$, making its formation through intervalley scattering an energetically uphill process~\cite{seligDarkBrightExciton2018,malicDarkExcitonsTransition2018,deilmannFinitemomentumExcitonLandscape2019, yu2019exploration,berghauser2018mapping}. Consequently, the population of this KQ exciton state is expected to depend on thermally assisted intervalley transfer. Previous TR-ARPES studies of ML MoS$_2$ have employed conducting substrates and above-bandgap excitation to focus on quasiparticle bandgap renormalization and ultrafast single-particle carrier dynamics at the K-valley~\cite{lee2021time,lin2022exciton,ulstrupUltrafastBandStructure2016}. However, the K- and Q-valley exciton energy landscape and the temperature-dependent scattering pathways governing K-to-Q exciton transfer in molybdenum-based TMDCs have so far not been directly resolved in momentum space. Resolving these features in momentum space requires a weakly screening substrate to avoid exciton quenching, as well as resonant pumping to resolve population transfers between excitonic states without contributions from above-bandgap quasiparticle excitations~\cite{fang2019control,reutzelProbingExcitonsTimeresolved2024}.

\begin{figure*}[t!]
\begin{center}
\includegraphics[width=1\textwidth]{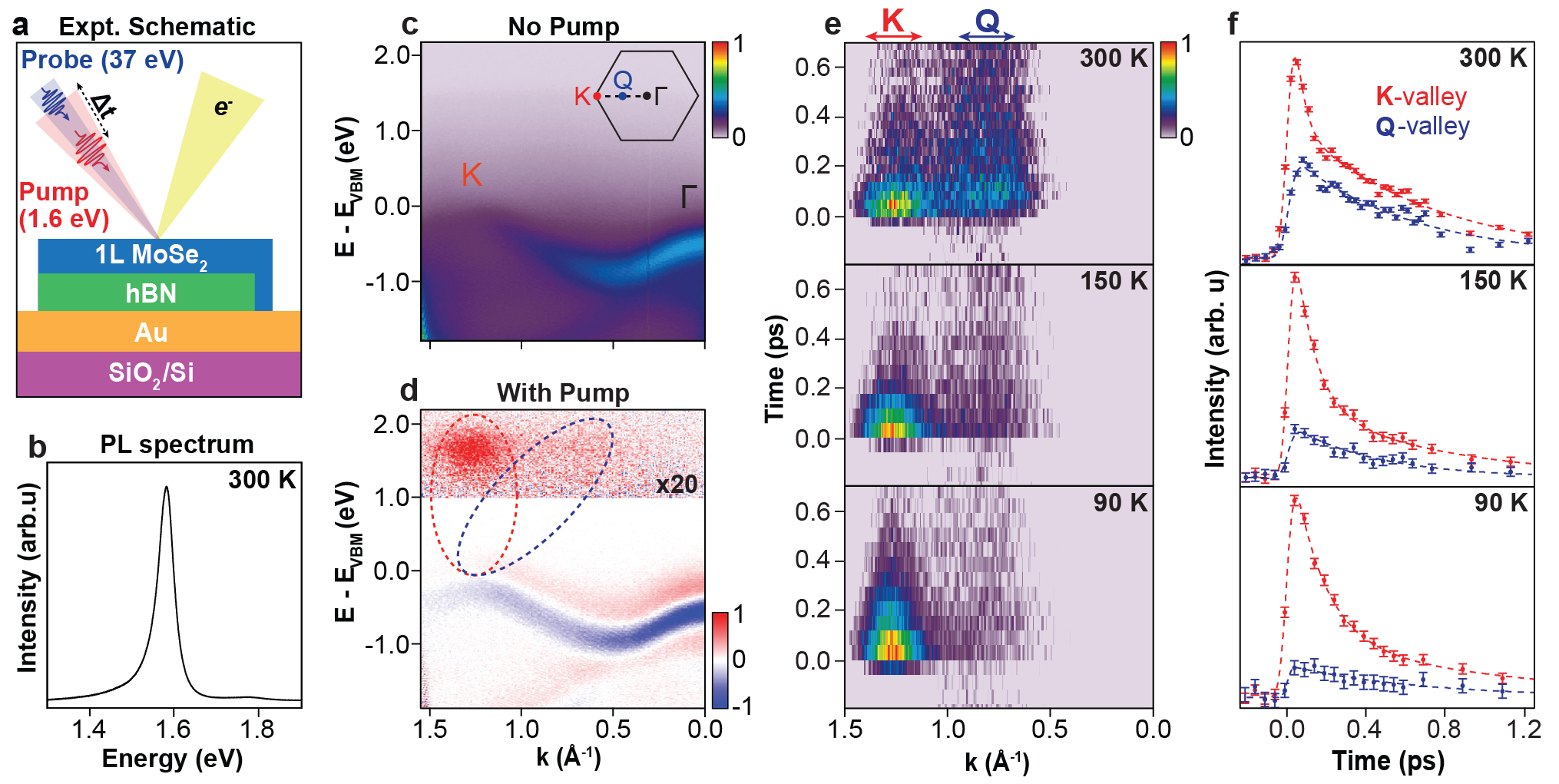}
\caption{(a) Schematic of the TR-µARPES experiment on an ML MoSe$_2$ flake, supported on hexagonal boron nitride on a gold-coated SiO$_2$/Si substrate. (b) Photoluminescence (PL) spectrum of the MoSe$_2$ flake. (c) Room-temperature µARPES spectrum of ML MoSe$_2$ without optical pumping along the $\mathrm{\Gamma}$-K direction of the hexagonal BZ shown in the inset. (d) Difference plot of the pumped ML MoSe$_2$ at a pump-probe delay of 100~fs obtained by subtracting data averaged over -300~fs to -50~fs. The intensity above 1~eV is scaled up 20 times. Red and blue ellipses illustrate signals from exciton states at the K- and Q-valleys with shared hole components at the K-valley valence band maximum. The pump fluence is 40~µJ/cm$^2$. (e) Momentum dependence of exciton dynamics at 300, 150, and 90~K, obtained by integrating the photoemission signal between 1.1 and 2.1~eV. The pump fluence is 95~µJ/cm$^2$. (f) K- and Q-valleys exciton dynamics with fits at temperatures of 300, 150, and 90~K obtained by integrating over the momentum windows marked at the top of (e).}
\label{Fig:1}
\end{center}
\end{figure*}

Here, we employ TR-ARPES with a microfocused extreme ultraviolet (XUV) probe beam (TR-µARPES) on ML MoSe$_2$ supported on hexagonal boron nitride (hBN) [Fig.~1(a)] to resolve the momentum- and time-dependent dynamics of exciton populations at the K- and Q-valleys. Using TR-µARPES at different lattice temperatures, we track the ultrafast formation of momentum-indirect exciton states and distinguish temperature-dependent intervalley transfer from excitation fluence-dependent nonlinear relaxation. Our results provide evidence for a thermally assisted uphill intervalley scattering pathway and reveal the competing processes governing momentum-indirect exciton formation and exciton lifetimes in 2D semiconductors.

Large-area ML MoSe$_2$ triangular flakes with side lengths of approximately 70~µm were synthesized by chemical vapor deposition~\cite{sahoo2018one} and transferred onto an exfoliated hBN flake via a dry transfer technique~\cite{castellanos2014deterministic, sahooQuasiparticleGapRenormalization2025}. An optical micrograph is provided in the Supplemental Material \cite{SMAT}. The photoluminescence spectrum in Fig.~1(b) shows a peak at 1.6~eV, consistent with the characteristic A-exciton emission of ML MoSe$_2$~\cite{arora2015exciton,rivera2015observation}. TR-µARPES measurements were performed at Artemis (Central Laser Facility, UK) using 55~fs optical pump pulses with a photon energy of 1.6 eV and XUV probe pulses with a photon energy of 37 eV. Photoelectrons were measured using a hemispherical electron analyzer equipped with a 2D detector. Raster scanning with a probe spot having full width at half maximum dimensions of 17~µm by 27~µm enabled selective measurements on the ML region. The total energy and momentum resolutions were better than 150~meV and 0.015~Å$^{-1}$, respectively, and the time resolution was 70~fs~\cite{SMAT}.

The steady-state electronic structure was obtained without optical pumping by recording the band dispersion along the $\mathrm{\Gamma}$–K direction [Fig.~1(c)], showing the valence band maximum (VBM) at K, as expected for ML MoSe$_2$~\cite{wilsonDeterminationBandOffsets2017,zhang2014direct,sahoo2026direct}.  The pump resonantly excites the A exciton at 1.6~eV, and the photoinduced intensity at a pump-probe delay of 100~fs is shown in Fig.~1(d). It reveals features above the valence band at K and Q, which we interpret as photoemission signatures of KK and KQ exciton populations~\cite{christiansenTheoryExcitonDynamics2019,rustagiPhotoemissionSignatureExcitons2018}. In Fig.~1(e), we compare the K- and Q-valley exciton populations at 300, 150, and 90~K using a constant pump fluence of 95~µJ/cm$^2$. To show the momentum dependence, the photoemission signal is integrated over a 1~eV energy window centered at 1.6~eV above the VBM. At 300 K, we observe a strong signal at both the K- and Q-valleys. At lower temperatures, the Q-valley signal decreases in intensity relative to that at K. This effect is quantified in Fig.~1(f), where we display the time distribution curves (TDCs) of the K- and Q-valley signals. The TDCs are formed by further integrating the photoemission intensity in Fig.~1(e) over 0.25~Å$^{-1}$ momentum windows centered at 1.27~Å$^{-1}$ for the K-valley and 0.8~Å$^{-1}$ for the Q-valley, as indicated at the top of Fig.~1(e). At 300 K, the Q-valley signal has a peak intensity of approximately 45\% of that at K, decreasing to 20\% at 150~K and further to 15\% at 90~K. At 300 K, we observe a delayed onset of the Q-valley exciton signal relative to the resonantly excited K-valley exciton signal, with a detailed analysis of the associated timescales provided in the Supplemental Material~\cite{SMAT}. This temporal evolution, together with the pronounced suppression of the Q-valley exciton signal upon cooling, supports ultrafast, thermally activated exciton population transfer between the K- and Q-valleys~\cite{madeo2020directly,helmrichPhononAssistedIntervalleyScattering2021}. Since this population transfer is strongest at room temperature, the question arises as to whether other relaxation channels become more prevalent at lower temperatures.

To investigate this, we analyze TDCs at 300, 150, and 90~K for different pump fluences in Fig.~2. We fit the TDCs using a consistent phenomenological approach to systematically compare the exciton dynamics at different fluences and temperatures. For the K-valley signals, the model includes a biexponential decay, while a single decay constant is used for the Q-valley TDCs. The extracted decay times characterize the measured relaxation components but are not assigned uniquely to individual microscopic processes. See \cite{SMAT} for details on the fitting procedure and additional extracted fit parameters. At 300~K [Fig.~2(a)], the normalized K-valley TDCs are practically identical across the investigated range of pump fluences. The dynamics are well described by the biexponential decay model with clear fast and slow relaxation components. The fast component is characterized by a decay time of $\tau_1\approx40$~fs, while the slower component has an average decay time of $\tau_2=860\pm110$~fs~\cite{SMAT}. In contrast, at 90~K in Fig.~2(b), the initial K-valley decay becomes systematically faster with increasing pump fluence, consistent with a nonlinear relaxation channel, such as density-dependent exciton-exciton annihilation  \cite{kumar2014exciton,sunObservationRapidExciton2014, steinhoff2017exciton}. Fig.~2(c) shows the time-dependent Q-valley photoemission intensity at 300~K for different pump fluences. Similar to the K-valley dynamics at 300~K, the observed decay is fluence-independent with a characteristic decay time of $\tau_Q = {580\pm75}$~fs. To summarize, Fig.~2(d) displays fast decay time constants, $\tau_1$, for all measured temperatures and fluences, extracted from biexponential fits to the K-valley dynamics. As mentioned above, $\tau_1$ is independent of fluence at 300~K. In contrast, at 90~K, $\tau_1$ decreases with increasing pump fluence, and at 150~K, the dynamics exhibit an intermediate behaviour. At a fixed pump fluence of 95~µJ/cm$^2$, the extracted K-valley decay times $\tau_1$ are $160\pm23$~fs at 90~K, $101\pm15$~fs at 150~K, and $41\pm9$~fs at 300~K. The faster K-valley relaxation at elevated temperatures, together with the pronounced suppression of the Q-valley response upon cooling [Fig. 1(f)], is consistent with the Q-valley exciton forming due to a thermally assisted K-to-Q intervalley scattering process, where the KQ exciton is higher in energy.

%\begin{figure*}[t!]
\begin{figure} [t] 
\begin{center}
\includegraphics[width=0.5\textwidth]{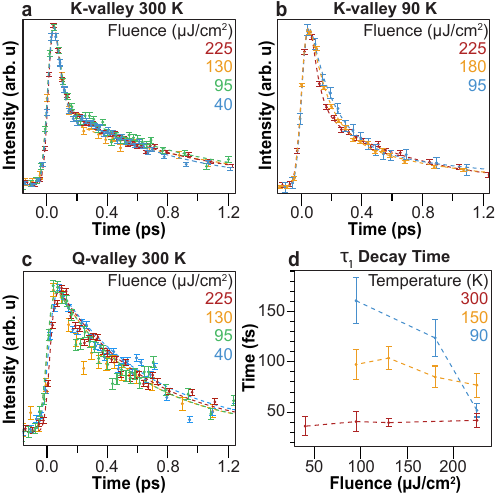}
\caption{K- and Q-valley exciton dynamics. (a) Time-dependent integrated photoemission intensity at the K-valley at 300~K for the indicated pump fluences. (b) Integrated intensity at the K-valley at 90~K for the indicated pump fluences. (c) Integrated intensity at the Q-valley at 300~K for the indicated pump fluences. The TDCs in (a)--(c) are normalized to their respective maxima. (d) Fast decay time $\tau_1$ extracted from biexponential fits to the K-valley dynamics at different temperatures and pump fluences.}
\label{Fig:2}
\end{center}
\end{figure}

To further establish the energetic ordering of the exciton states, we examine the relative energies of the K- and Q-related photoemission features [Fig.~3(a)]. Energy distribution curves (EDCs) were extracted at 300~K at a pump-probe delay of 200~fs by integrating over momentum windows of 0.25~\AA$^{-1}$ around the respective valleys, with the K-valley VBM as the energy reference. Lorentzian fits yield a photoemission peak separation of $\mathrm{\Delta E}=50\pm20$~meV, with the Q-valley feature at higher energy. We consistently observe the Q-valley exciton signal at a higher energy than that at K and extract the energy separation here from a high-statistics data set with high signal-to-noise ratios for both the K- and Q-valley signals~\cite{SMAT}. Because photoemission from exciton states involves electron removal, this energy difference is consistent with a higher-energy KQ exciton state relative to the KK state, provided both states share the same hole contribution at the K-valley VBM and have comparable final-state effects~\cite{rustagiPhotoemissionSignatureExcitons2018, manExperimentalMeasurementIntrinsic2021,christiansenTheoryExcitonDynamics2019}. 

\begin{figure} [t] 
\begin{center}
\includegraphics[width=0.495\textwidth]{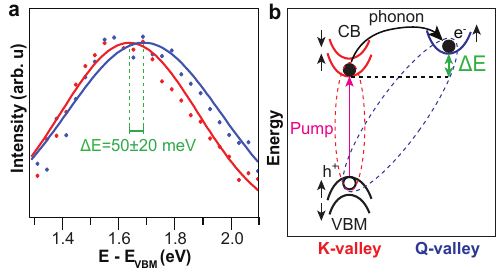}
\caption{(a) EDC at K (red) and Q (blue) valleys at 300 K and a pump-probe delay of 200 fs, with Lorentzian fits on a linear background. The pump fluence is 225 µJ/cm$^2$. (b) Schematic illustration of phonon-assisted, energetically uphill intervalley exciton scattering process from the KK to KQ exciton state.}
\label{Fig:3}
\end{center}
\end{figure}

The combined momentum-, time-, and temperature-resolved observations demonstrate a thermally activated, energetically uphill K-to-Q intervalley transfer pathway [Fig.~3(b)], in contrast to the predominantly downhill or nearly resonant pathways previously investigated in tungsten-based TMDCs. While phonon emission can occur both spontaneously and through stimulation by the existing phonon population, phonon absorption requires a finite phonon population. Consequently, unlike downhill scattering, which can proceed via spontaneous phonon emission, uphill scattering mediated by phonon absorption is strongly suppressed upon cooling~\cite{selig2016excitonic,berghauser2018mapping,moody2016exciton}. Previous studies have identified zone-edge longitudinal acoustic phonons as important for intervalley exciton scattering in ML TMDCs~\cite{wang2023coherent,jin2014intrinsic,helmrichPhononAssistedIntervalleyScattering2021,cervantes2026coherent}. For ML MoSe$_2$, these have energies of approximately 20~meV~\cite{baeKpointLongitudinalAcoustic2022}. Although the phonon modes mediating the observed K-to-Q exciton population transfer cannot be uniquely identified, this energy scale illustrates the strong temperature dependence of phonon occupation. For a representative phonon energy of 20~meV, the mean phonon occupation numbers are 0.86 at 300~K, 0.27 at 150~K, and 0.08 at 90~K. Although the relative Q-valley photoemission intensity does not directly quantify the intervalley scattering rate~\cite{selig2016excitonic,berghauser2018mapping}, its suppression upon cooling [Fig.~1(f)] is consistent with the pronounced reduction in phonon occupation.

As the Q-valley response is suppressed upon cooling, the increasing fluence dependence of the K-valley decay suggests a greater relative contribution from nonlinear exciton recombination [Fig.~2(d)]~\cite{kumar2014exciton,liu2017coupled}. At elevated temperatures, efficient intervalley scattering may redistribute the exciton population among multiple valleys, reducing the exciton density retained at K and thereby limiting density-dependent recombination within the K-valley population at the measured fluences~\cite{kuhn2020excitonic}. The thermal accessibility of momentum-indirect exciton states thus influences the competition between linear and nonlinear relaxation channels. Since the photoemission feature at K also may contain contributions from spin-dark K$_\uparrow$K$_\downarrow$ excitons [Fig.~3(b)], a microscopic description of this interplay would require resolving the dynamics of individual exciton species and the scattering channels connecting them.  Future experiments with improved energy resolution could distinguish contributions from these excitons associated with the spin-split valence- and conduction-band states at K [Fig.~3(b)], predicted theoretically~\cite{kosmider2013large,kormanyos2015k} and associated with the experimentally established spin-forbidden exciton fine structure in ML MoSe$_2$~\cite{luMagneticFieldMixing2020,robertMeasurementSpinforbiddenDark2020}. This could reveal how spin-dependent scattering pathways govern uphill intervalley exciton transfer and the subsequent exciton dynamics. Furthermore, circularly polarized pump light could selectively excite either KK or K$'$K$'$ excitons, enabling investigations of uphill scattering and its influence on momentum-indirect KK$'$ exciton populations~\cite{zhuHolisticViewDynamics2025,kunin2023momentum}. Combining these approaches with temperature- and fluence-dependent measurements could reveal how exciton spin and valley configurations govern population redistribution and nonlinear recombination, providing a route toward controlling competing exciton relaxation pathways in molybdenum-based 2D semiconductors. \newline

In conclusion, we directly track the ultrafast buildup of a momentum-indirect Q-valley exciton photoemission signal in monolayer MoSe$_2$. The pronounced suppression of this signal upon cooling, together with the higher-energy Q-valley photoemission feature, supports a phonon-assisted, energetically uphill K-to-Q intervalley exciton transfer pathway, distinct from those previously investigated in tungsten-based TMDCs. The increasing fluence dependence of K-valley relaxation at low temperatures further reveals the competing influence of nonlinear relaxation when intervalley transfer is suppressed. Together, these observations demonstrate how phonon-assisted intervalley scattering and nonlinear relaxation jointly shape the formation and evolution of momentum-indirect excitonic populations in multivalley 2D semiconductors. \newline

Acknowledgement: The work was funded/co-funded by the European Union (ERC grant EXCITE with Project No. 101124619). This project is funded by the EU’s Horizon Europe programme under grant agreement No. 101131771 Lasers4EU. C.S. acknowledges the Marie Sklodowska-Curie Postdoctoral Fellowship (proposal No. 101059528). C.S. acknowledges Laurenz Rettig for the helpful discussion. Views and opinions expressed are however those of the author(s) only and do not necessarily reflect those of the European Union or the European Research Council. Neither the European Union or the granting authority can be held responsible for them. P.H. thanks the Novo Nordisk Foundation (Grant No. NNF23OC0085585) and the Independent Research Fund Denmark  (Grant No. 4258-00002B). P.K.S. acknowledges the Department of Science and Technology (DST) (Project Code: DST/NM/TUE/QM-1/201) and National Quantum Mission (NQM) project DST/QTC/NQM/ QMD/2024/4/(G), India. The authors acknowledge funding from the Novo Nordisk Foundation (Project Grant NNF22OC0079960), VILLUM FONDEN under the Villum Investigator Program (Grant No. 25931). K.W. and T.T. acknowledge support from the JSPS KAKENHI (Grant Numbers 21H05233 and 23H02052) and the World Premier International Research Center Initiative (WPI), MEXT, Japan. 

\newpage
\section{SUPPLEMENTAL MATERIAL} 
\tableofcontents

\section{Sample Preparation}
The sample was fabricated by combining chemical vapor deposition (CVD) growth with a subsequent dry-transfer stacking technique. Monolayer MoSe$_2$ flakes were synthesized via a one-pot water-assisted CVD process using bulk MoSe$_2$ as the precursor. During growth, the precursor was maintained at \(1050^\circ\mathrm{C}\), while the growth substrate was held downstream at \(780-800^\circ\mathrm{C}\). In the initial growth stage, a \(\mathrm{N_2} + \mathrm{H_2O}\) atmosphere promotes the oxidation of MoSe$_2$ into volatile Mo suboxides and H$_2$Se, facilitating the growth of monolayer MoSe$_2$ \cite{sahoo2018one}. Subsequently, the carrier gas was switched to \(\mathrm{Ar} + 5\%\ \mathrm{H_2}\), which reduces the Mo sub-oxides to metallic Mo, thereby terminating further MoSe$_2$ growth. The furnace was then cooled to room temperature. \newline

The dry-transfer process was carried out using a polycarbonate film supported on a polydimethylsiloxane stamp to pick up the CVD-grown MoSe$_2$ flakes. The flakes were then carefully aligned and transferred onto an exfoliated hexagonal boron nitride (hBN) flake with a thickness of approximately 30~nm. The resulting MoSe$_2$/hBN heterostructure was subsequently transferred onto a gold-coated \(\mathrm{Si/SiO_2}\) substrate such that a portion of the MoSe$_2$ flake remained in direct contact with the gold electrode, providing an electrical ground during the measurements. Prior to the transfer, a 50~nm thick Au layer was patterned on the \(\mathrm{Si/SiO_2}\) substrate using standard photolithography. Following assembly, the sample was sequentially immersed in chloroform, acetone, and isopropanol for 1~minute each to remove residual polycarbonate. The cleaned sample was then annealed at \(250^\circ\mathrm{C}\) for 5~h in a forming-gas atmosphere (5\% \(\mathrm{H_2}\) in Ar), which further removed residual contaminants.

\begin{figure}[h]
  \includegraphics[width=0.75\textwidth]{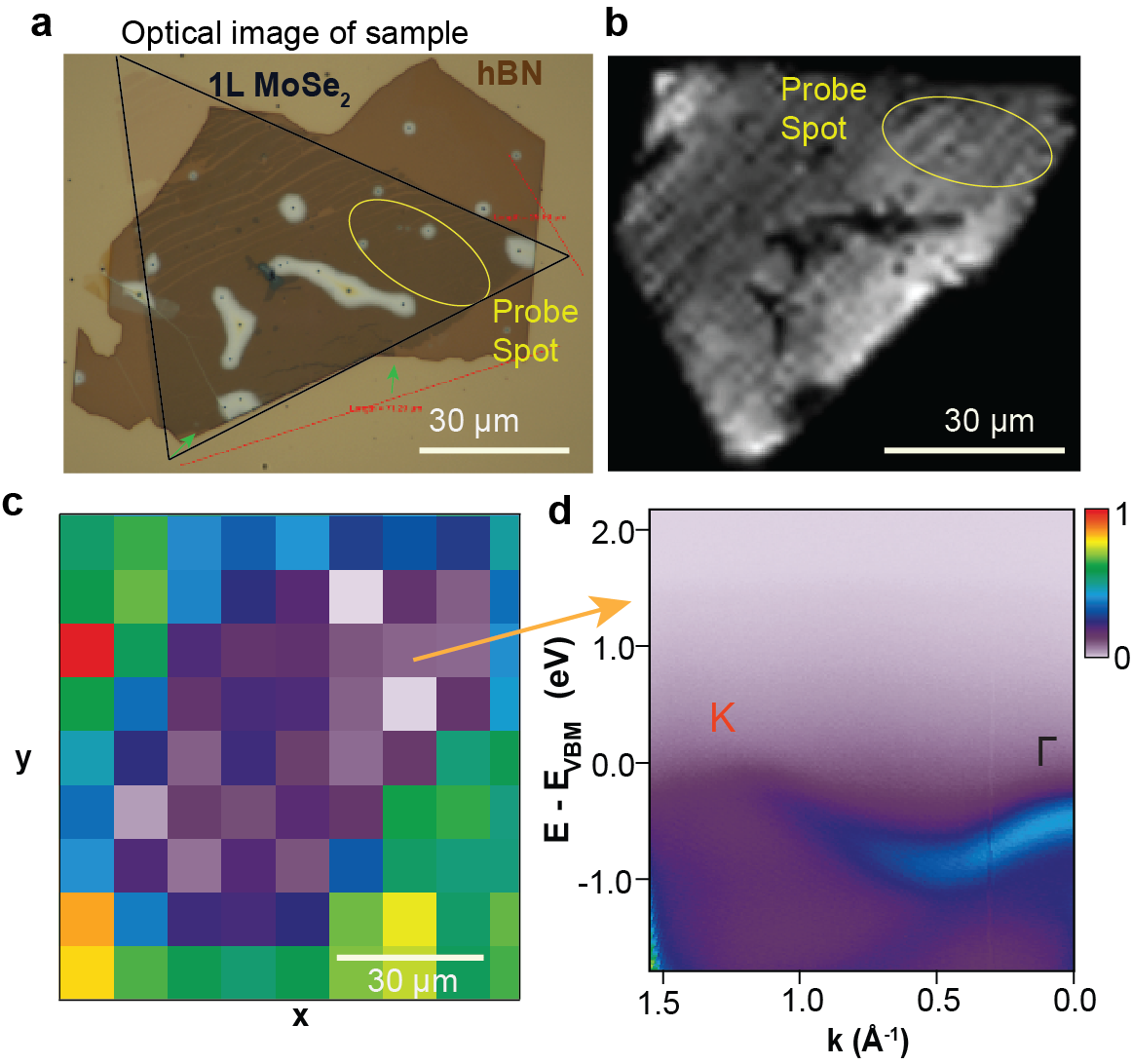}
  \caption{Optical and photoemission characterization of the MoSe$_2$/hBN sample. (a) Optical micrograph of the monolayer MoSe$_2$ flake supported on hBN on the Au-patterned substrate, as shown in Fig.~1(a) of the main text. The monolayer MoSe$_2$ and hBN flakes are outlined in black and appear in similar colors in the image. The highlighted ellipse indicates the approximate XUV probe region. (b) Spatially resolved photoluminescence intensity map at approximately 1.6~eV. The highlighted ellipse indicates the region selected for photoemission measurements. (c) Spatially resolved photoemission intensity map obtained by integrating over an energy window of 0.3~eV and a momentum window of 0.2~\AA$^{-1}$. The arrow indicates the position selected for momentum-resolved measurements. (d) Equilibrium photoemission band dispersion along the $\mathrm{\Gamma}$--K direction, measured before optical excitation.}
 \label{S1}
\end{figure}

\section*{Optical Characterization}
Optical microscopy images were acquired using a Nikon optical microscope equipped with a $100\times$ objective (numerical aperture, NA = 0.9). Fig.~4(a) shows the triangular monolayer MoSe$_2$ domains supported on hBN, with a scale bar of 30~µm. The MoSe$_2$ domains and surrounding hBN regions are indicated in the image. Room-temperature photoluminescence (PL) measurements were performed using a commercial Renishaw Raman--PL spectrometer with a continuous-wave laser operating at 532~nm (2.33~eV). The excitation beam was focused onto the sample using a $100\times$ objective (NA = 0.85), which also collected the emitted PL in a backscattering geometry. The collected light was dispersed using a 1200~lines/mm diffraction grating and detected with a two-dimensional charge-coupled device array. The spectral resolution was approximately 300~µeV. Spatially resolved PL mapping was performed with a step size of 2~µm. The resulting PL intensity map is presented in Fig.~4(b), where the highlighted ellipse indicates the region selected for subsequent photoemission measurements. The PL intensity map shows a spatially extended emission region within the monolayer MoSe$_2$ flake, allowing the photoemission measurements to be performed within the selected monolayer region. Fig.~4(c) presents the spatially resolved ARPES intensity map used to select the measurement position, while Fig.~4(d) shows the corresponding equilibrium electronic band dispersion along the $\mathrm{\Gamma}$--K direction.

\section*{Time-resolved ARPES Measurements}
Microfocused time- and angle-resolved photoemission spectroscopy (TR-µARPES) measurements were performed at the Artemis facility of the Central Laser Facility (CLF), Rutherford Appleton Laboratory, UK~\cite{thireVersatileHighaveragepowerUltrafast2023}. The experiment employed an optical pump and an extreme-ultraviolet (XUV) probe generated from a Yb-pumped optical parametric chirped-pulse amplification (OPCPA) laser system operating at a repetition rate of 100 kHz. The laser delivered pulses with a duration of 55 fs and a central wavelength
of 1550 nm, which was frequency-doubled to 775 nm (1.6 eV). A portion of the frequency-doubled output was used as the optical pump pulse and the remaining laser output was focused into an argon-filled gas cell to generate high-order harmonics for the XUV. A single harmonic was selected from the high-harmonic spectrum using an XUV grating. The selected XUV harmonic probe was focused onto the sample using toroidal optics, at an angle off incidence by 27$^\circ$, producing an approximately elliptical spot with FWHM dimensions of $17\times27$~µm. Photoelectrons were detected using a SPECS PHOIBOS 100 hemispherical analyzer equipped with a 2D detector (SPECS GmbH). The sample was aligned to record the electronic dispersion along the $\mathrm{\Gamma}$--K direction. Measurements were performed at sample temperatures of 90, 150, and 300~K over a range of incident pump fluences. The overall energy and momentum resolutions were better than 150 meV and 0.015 \AA$^{-1}$, respectively. 

We estimate the time resolution from the measured rise of the resonantly excited A exciton at the K-valley, as this is inherently limited by the time resolution. As described in the next section, this rise is well described by a Heaviside step function convoluted with a Gaussian [Fig. 5(a)]. In an initial analysis using the Gaussian width as a free parameter across our K-valley exciton data, this Gaussian width was found to be $70\pm8$ fs. The midpoint of this rise is taken as time zero, at which the pump and probe pulses are in temporal overlap.

Energy-distribution curves (EDCs) extracted at the K and $\mathrm{\Gamma}$ points were fitted using Lorentzian functions on linear backgrounds [Fig. 5(b)]. The K-point EDC is used to determine the valence band maximum. The time-dependent position of the valence-band feature at $\mathrm{\Gamma}$ was used to track and correct for pump-induced rigid energy shifts in the photoemission spectra.

\begin{figure}[h]
  \includegraphics[width=1\textwidth]{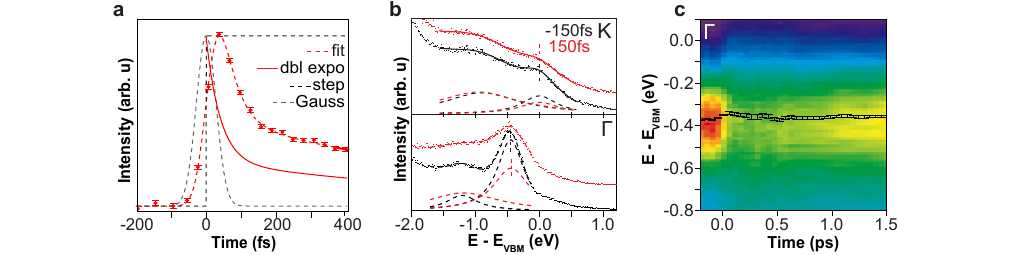}
  \caption{(a) Example fit of the K-valley exciton signal, according to the model described below. Here, the Gaussian width is a free fit parameter, and is found to be $72\pm5$~fs. (b) EDCs at K and $\mathrm{\Gamma}$ points fitted  with Lorentzian functions on linear backgrounds. The individual fit components are indicated by dotted lines, and the fitted valence band peak positions at K and $\mathrm{\Gamma}$ are marked. (c) Time-dependent position of the valence band features at $\mathrm{\Gamma}$ used to track rigid energy shifts before correction. The black line indicates the fitted peak position. The pump fluence here is 225 µJ/cm$^2$, and the sample temperature is $90$ K.}
  \label{fig:VBM}
\end{figure}

\section*{Analysis of Exciton Dynamics} 
As described in the main, we extract the time-dependent photoemission signal at the K- and Q-valleys. The average photoemission intensity measured at negative pump-probe delays between $-300$ and $-50$~fs is then subtracted from each time-dependent signal to remove the pre-excitation background. The resulting traces are referred to as time-distribution curves (TDCs). The uncertainty associated with each data point in a TDC is the combined error from the time averaged removed pre-excitation background and the square root of the raw, momentum-integrated signal. The K-valley TDCs were fitted using a biexponential decay model with two amplitudes ($A_i$) and corresponding decay time constants ($\tau_i$). The model was multiplied by a Heaviside step function ($H$) at a position $t_H$ to describe the onset of the photoinduced signal and subsequently convolved with a Gaussian ($G$) where we choose a fixed FWHM of 70 fs to allow for consistent comparison of extracted fit parameters~\cite{dogadovDissectingIntervalleyCoupling2026}:
\begin{equation}
    I\approx H(t-t_H)\cdot\left[\sum_{i=1}^{2} A_i \exp(-\frac{t-t_H}{\tau_i})\right]*G(\mathrm{FWHM}=70 \mathrm {fs})
\end{equation}

In addition to the data presented in Fig. 1 and Fig. 2 of the main text, we present additional data and extracted fit parameters. Fig. 6(a) shows representative K- and Q- valley TDCs at short delay times normalized to their respective peak intensities. The rise of the photoemission signal of the Q-valley exciton is observed to be delayed compared to the K-valley. At early delay times (within the pump duration), the K- and Q-valley rise times are influenced by the finite time resolution \cite{meyerLineShapesTime2025}. In the above fitting model, the position $t_H$ of the Heaviside step function is a fit parameter that describes a rise onset time for the K-valley and Q-valley signals, which accounts for the resolution effects. By fitting our data at 300 K at different fluences, we obtain a relative onset delay, $t_{H,Q}-t_{H,K}$, of 10-15 fs with uncertainties of 5-10 fs. Alternatively, following the approach used in the similar experimental configuration~\cite{madeo2020directly}, we extract a characteristic timescale of $83 \pm 6$ fs from the time interval between the rise of the K-valley signal and the maximum of the Q-valley signal. Despite being on the limits of time resolution and the aproach considered to calculate the time difference, the observed delayed onset of the Q-valley exciton is congruent with an ultrafast K-to-Q valley population transfer. 

Fig. 6(b) is the fitted $\tau_Q$ decay times, which give the average $\tau_Q=580\pm75$ fs. Fig. 6(c) shows the K-valley TDCs at 150 K at different fluences. Fig. 6(d) shows the fitted $\tau_2$ decay time from the biexponential fits at different pump fluences and temperatures.

\begin{figure}[h]
  \includegraphics[width=1\textwidth]{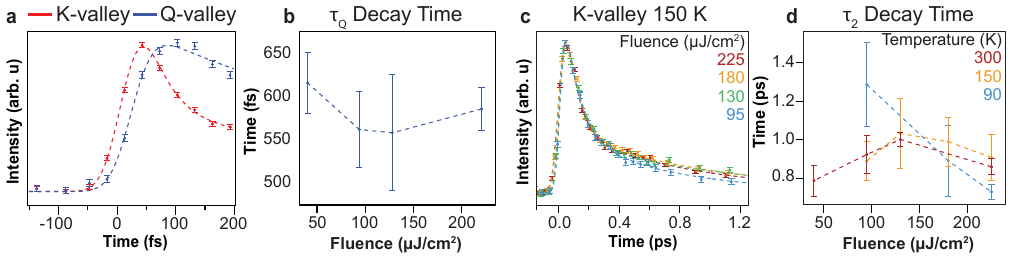}
  \caption{Additional analysis of exciton dynamics.
(a) K- and Q-valley TDCs at 300 K and 225 µJ/cm$^2$ normalized to the same peak intensity at short delay times. The fitted Q-valley onset is delayed by $t_{H,Q}-t_{H,K}=12\pm5$~fs compared to the K-valley.
(b) Characteristic Q-valley decay times extracted from single-exponential fits at different fluences.
(c) K-valley TDCs with fits at 150 K at different fluences.
(d) $\tau_2$ decay time extracted from biexponential fits of K-valley dynamics at different temperatures and fluences.}
  \label{fig:Fit2}
\end{figure}
\newpage
\section*{K- and Q-valley Exciton Photoemission Energies} 
To determine the K- and Q-valley exciton energy, we extract EDCs above 1 eV from the K- and Q-valley and subtract a time-averaged preexcitation background between -300 to -50 fs. Like the TDCs, the error of each data point is the combined error of the subtracted background and the square root of the momentum-integrated signal. The EDCs are fitted with Lorentzian functions on a linear background weighted according to the energy-dependent uncertainties.

As shown in Fig. 7, the Q-valley photoemission feature is consistently observed at higher energies than the K-valley feature. Although the energy separation is smaller than the instrumental energy resolution, the peak positions of the individual spectral features can be determined with substantially higher precision through fitting, provided sufficient counting statistics. To quantify the energy shift, we consider a high-statistics data set at room temperature with a pump fluence of 225 µJ/cm$^2$. We take EDCs at early time delays, where the excited state signal has sufficient signal-to-noise ratios, but exclude delay times within the initial thermalization. By fitting the integrated EDCs between 150-210 fs, we obtain an energy difference of $50\pm20$ meV. The energy difference is extracted from the fitted peak positions of the K- and Q-valley EDCs, with a combined uncertainty of 20~meV obtained from the weighted fits. To further assess this uncertainty, we generate 1000 synthetic spectra for each EDC by adding random noise to the fitted spectrum according to the experimental uncertainty at each energy point and repeat the fitting procedure. The standard deviations of the resulting peak positions yield a combined uncertainty of 19~meV for the energy difference, in good agreement with that obtained from the weighted fits.

\begin{figure}[h]
  \includegraphics[width=1\textwidth]{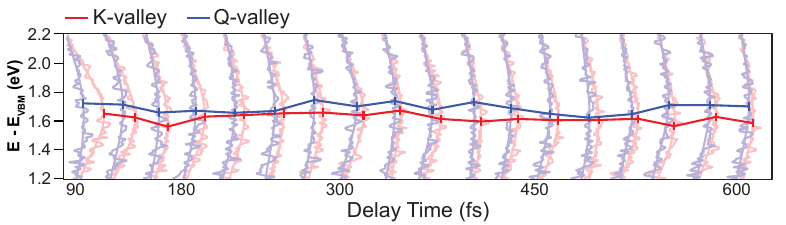}
  \caption{Analysis of the K- and Q-valley exciton energies. Momentum integrated EDCs at different delay times with Lorentzian fits on a linear background. The fitted peak position at each time delay is indicated on top. Pump fluence is 225 µJ/cm$^2$, and sample temperature is $300$ K.}
  \label{fig:Edel}
\end{figure}

\section*{Excitation Density and Assessment of the Excitonic Regime}
The optical pump spot size at the sample was characterized by imaging the beam spot on a yttrium aluminum garnet (YAG) under the same focusing geometry as employed during the measurements. The camera images visible-range luminescence in the YAG. Assuming the measured intensity is dominated by second order, two-photon processes, an elliptical pump beam with $1/e^2$ diameters of $400$~µm by $425$~µm is estimated. The laser repetition rate was 100~kHz, and the average pump power, measured before the vacuum viewport, ranged from 6.3 to 35.5~mW between measurements. Assuming a Gaussian spatial profile and accounting for a transmission coefficient of 0.95 for the final focusing mirror and a pump incidence angle of $27^\circ$, the estimated peak incident fluence ranged from approximately $40$ to $225~$µJ/cm$^2$. The estimated fluences are subject to uncertainties associated with the determination of the large pump spot size and its spatial intensity distribution. To estimate the photoexcitation density, we assume an absorbance of approximately 6\% for a free-standing MoSe$_2$ monolayer at the pump photon energy of 1.6~eV. The effect of the hBN substrate is approximated by the factor $4/(n_s+1)^2$, with $n_s=1.8$~\cite{madeo2020directly, manExperimentalMeasurementIntrinsic2021, PhysRevB90205422, pierretDielectricPermittivityConductivity2022}, yielding an effective absorbance of approximately 3\%. Assuming that each photon absorbed at resonance initially generates one electron--hole pair, the estimated peak photoexcitation density is approximately $4.6\times10^{12}$ to $2.6\times10^{13}~\mathrm{cm}^{-2}$. 

These estimated photoexcitation densities lie within the density range of $10^{12}$--$10^{13}$~cm$^{-2}$ in which an excitonic Mott transition has been reported~\cite{chernikovPopulationInversionGiant2015,steinhoff2017exciton,meckbachGiantExcitationInduced2018,liuDirectDeterminationBandGap2019,dasDielectricScreeningmodulatedExcitonic2026a}. We therefore investigate our data for evidence that the photoemission signals we observe above the valence band are from excitons, rather than quasi-free carriers in the conduction band. At sufficiently high excitation densities, many-body interactions can induce substantial band-gap renormalization, with energy shifts of several hundred meV~\cite{chernikovPopulationInversionGiant2015, ulstrupUltrafastBandStructure2016, liuDirectDeterminationBandGap2019}. In our measurements, no comparably large shifts of the valence-band features at K or $\mathrm{\Gamma}$ are observed [Fig.~\ref{fig:VBM}]. Further evidence is provided by the excitation-density dependence of the population dynamics. Previous time-resolved core-level photoemission measurements have distinguished excitonic and unbound-carrier contributions through their different relaxation behavior~\cite{dendzikObservationExcitonicMott2020}. At 300~K, the normalized photoemission transients exhibit identical relaxation behavior over the investigated fluence range [Fig.~2(a) of the main text], without additional components at higher excitation densities. These observations support the assignment of exciton states as the dominant contribution to the photoemission signal.

Data availability: The data supporting the findings of this study will be made available on Zenodo at https://doi.org/ 10.5281/zenodo.24783217.

\bibliography{refs}
%\bibliography{SI}
\end{document}